\documentclass[aps,prl,reprint,superscriptaddress,amsmath,amssymb,longbibliography,nofootinbib,floatfix]{revtex4-2}
\usepackage[T1]{fontenc}
\usepackage[utf8]{inputenc}
\usepackage{lmodern,microtype,amsthm,mathtools,xurl}
\usepackage{xcolor}
\definecolor{ink}{HTML}{245765}
\usepackage{tikz}
\usetikzlibrary{shapes.geometric}
\tikzset{
 tnedge/.style={draw=black!55,line width=0.6pt},
 tnterminal/.style={draw=black!65,fill=white,rounded corners=1pt,
   minimum size=5mm,inner sep=2pt,font=\small},
 tncenter/.style={circle,draw=ink,fill=ink,text=white,
   minimum size=6mm,inner sep=1pt,font=\small},
 tnidentity/.style={rectangle,draw=black!45,fill=black!9,
   minimum size=5.5mm,inner sep=1pt,font=\small},
 tnraw/.style={diamond,draw=black!65,fill=white,
   minimum size=6mm,inner sep=1pt,font=\scriptsize},
 tnregion/.style={draw=ink,dashed,fill=ink!6,rounded corners=3pt}
}
\newcommand{\TwoTensorCandidateSketch}[1]{%
 \begin{tikzpicture}[x=1.1cm,y=1.1cm,font=\small]
  \ifnum#1=1
   \path[tnregion] (-1.82,-.44) rectangle (1.82,.44);
   \node[ink] at (0,-.67) {$W$};
  \else
   \path[tnregion] (-1.82,-.44) rectangle (-.20,.44);
   \path[tnregion] (1.18,-.44) rectangle (1.82,.44);
   \node[ink] at (-1,-.67) {$U$};
   \node[ink] at (1.5,-.67) {$U$};
  \fi
  \coordinate (a) at (-1.5,0); \coordinate (b) at (1.5,0);
  \coordinate (x) at (-.55,0); \coordinate (y) at (.55,0);
  \coordinate (cl) at (-.55,1.12); \coordinate (cr) at (.55,1.12);
  \draw[tnedge] (a)--node[above] {$5$}(x);
  \draw[tnedge] (x)--node[below,yshift=-2pt,fill=white,inner sep=.5pt] {$3$}(y);
  \draw[tnedge] (y)--node[above] {$4$}(b);
  \draw[tnedge] (x)--node[left] {$1$}(cl);
  \draw[tnedge] (y)--node[right] {$5$}(cr);
  \node[tnterminal] at (a) {$A$}; \node[tnterminal] at (b) {$B$};
  \node[tnterminal] at (cl) {$C$}; \node[tnterminal] at (cr) {$C$};
  \node[tncenter] at (x) {$\Delta$};
  \ifnum#1=1
   \node[tncenter] at (y) {$\Delta$};
   \draw[draw=red!52!brown!85!black,line width=.8pt] (0,-.10)--(0,.20);
   \node[text=red!52!brown!85!black] at (0,.64) {$\Gamma_W$};
  \else
   \node[tnidentity] at (y) {$I$};
  \fi
 \end{tikzpicture}%
}
\usepackage[colorlinks=true,linkcolor=ink,citecolor=ink,urlcolor=ink]{hyperref}
\theoremstyle{definition}
\newtheorem{theorem}{Theorem}
\newtheorem{lemma}[theorem]{Lemma}

\DeclareMathOperator{\Tr}{Tr}
\DeclareMathOperator{\rank}{rank}
\newcommand{\E}{\mathbb E}
\newcommand{\Prob}{\mathbb P}
\newcommand{\RR}{\mathcal R}
\newcommand{\SR}{S_R}

\newcommand{\op}{\mathrm{op}}
\newcommand{\id}{\mathrm{id}}
\newcommand{\bulk}{V_{\mathrm b}}
\newcommand{\Eqref}[1]{Eq.~\eqref{#1}}

\newcommand{\figref}[1]{Fig.~\ref{#1}}
\hypersetup{pdftitle={Reflected Entropy in Random Tensor Networks IV: The Final Summit},
 pdfauthor={Chris Akers, Thomas Faulkner, Simon Lin, Pratik Rath},
 pdfsubject={Triway cuts, entanglement wedge cross sections and formal verification}}
\begin{document}
\title{Reflected Entropy in Random Tensor Networks IV:\texorpdfstring{\\}{ }The Final Summit}
\author{Chris Akers}
\affiliation{Department of Physics and Center for Theory of Quantum Matter,
University of Colorado Boulder, Boulder, CO 80309, USA}
\author{Thomas Faulkner}
\affiliation{Department of Physics, University of Illinois,
1110 W. Green St., Urbana, IL 61801-3080, USA}
\author{Simon Lin}
\affiliation{Santa Cruz Institute for Particle Physics, University of California Santa Cruz, 1156 High St., Santa Cruz, CA 95064, USA}
\author{Pratik Rath}
\affiliation{Department of Theoretical Physics, Tata Institute of Fundamental Research, Homi Bhabha Rd, Mumbai 400005, India}
\affiliation{Department of Physics, Indian Institute of Technology Bombay,
Powai, Mumbai 400076, India}
\begin{abstract}
In a general random tensor network, we prove that the reflected entropy equals twice the entanglement wedge cross section at leading order in the large bond dimension limit, away from entanglement wedge phase transitions.
Our proof relies on the idea of centering and gives a concrete realization of the conjectured effective description of the canonical purification, in which different components of the wavefunction correspond to different choices of entanglement wedge.
We also prove the conjectured triway cut formula for the R\'enyi reflected entropy at every fixed real index $n>1$.
\end{abstract}
\maketitle
\setcounter{secnumdepth}{2}
\section{Introduction}
The reflected entropy $S_R(A:B)$ is the von Neumann entropy of $AA^*$ in the canonical
purification $|\sqrt{\rho_{AB}}\rangle$ on the doubled system $AB\sqcup A^* B^*$. In AdS/CFT, it has been conjectured that $S_R=2EW$, where $EW$ is the entanglement wedge cross section~\cite{DF}. Random
  tensor networks (RTNs) serve as toy models of AdS/CFT~\cite{RTN}, modeling fixed-area states in the gravitational path integral \cite{AR,DHM,DM}. Thus, RTNs provide a concrete setting where this relation can be understood. 
  
In a series of papers~\cite{AFLRI,AFLRII,AFLR}, we established a triway cut formula for the R\'enyi reflected entropy $S_R^{(n)}$ at integer $n>1$, assuming a unique entanglement wedge and a unique minimizing triway cut. Its naive continuation to $n=1$ suggested the $S_R=2EW$ duality.

In this Letter, we complete this program by proving the $S_R=2EW$ duality, as well as the conjectured triway cut formula for every fixed real $n>1$, including transitions between competing triway cuts.

A key new idea used in this proof is that of ``centering'' the random tensors in the doubled state $|\rho_{AB}\rangle$, which effectively decomposes the calculation into different components of the wavefunction where the entanglement wedge is chosen differently. This provides a concrete version of the effective description of the canonical purification $|\sqrt{\rho_{AB}}\rangle$ proposed in \cite{AFLRI,AFLRII} based on numerical and resolvent calculations of the reflected entanglement spectrum. Treating the calculation component by component is also precisely what allows a simple continuation in $n$.

\section{Setup and Overview of Results}\label{sec:setup}
Consider a fixed finite undirected graph with vertex set $\mathcal V$ and boundary $A\sqcup B\sqcup C$, with all three regions nonempty. Edges carry maximally entangled bonds of dimension $d_e=\chi^{w_e}$, with fixed $w_e>0$~\cite{RTN}. We take $\chi\to\infty$ along a sequence for which these dimensions are integers.
In the standard RTN, bulk vertices carry independent complex Haar-random unit tensors. We instead use independent complex Gaussian tensors, which give the same distribution for normalized quantities~\cite{CPWW}.
Denote the normalized state by $|\psi\rangle_{ABC}$ and let $\rho_{AB}=\Tr_C|\psi\rangle\langle\psi|$.

The canonical purification and its reflected density matrix are
\begin{equation}\label{eq:CP}
 |\Psi\rangle=|\sqrt{\rho_{AB}}\rangle,\qquad
 \sigma=\Tr_{BB^*}|\Psi\rangle\langle\Psi|.
\end{equation}
We write $S_R(A:B)=-\Tr\sigma\log\sigma$. We assume that the entanglement wedge $W$ of $AB$ is unique.\footnote{For the behavior near phase transitions, see Refs.~\cite{AFLRI,AFLRII} for RTNs, Ref.~\cite{WestCoast} for JT gravity, and Ref.~\cite{RathSmoothing} for a general analysis of semiclassical states in gravity.}
That is, $W$ is the unique vertex region containing $A\sqcup B$ and excluding $C$ that minimizes the weight of its boundary $\partial W$. Denote this minimum by $\gamma_W=\mathcal A(AB:C)$.
Let $\Gamma_W$ be the minimum $A:B$ cut inside $W$. The minimizing cut need not be unique.
In entropy units, the entanglement wedge cross section is $EW(A:B)=\Gamma_W\log\chi$.
         
\begin{theorem}[Reflected entropy]\label{thm:SR}
Under these assumptions, we have in probability
\begin{equation}\label{eq:canonical}
 \frac{S_R(A:B)}{\log\chi}\longrightarrow2\Gamma_W.
\end{equation}
\end{theorem}

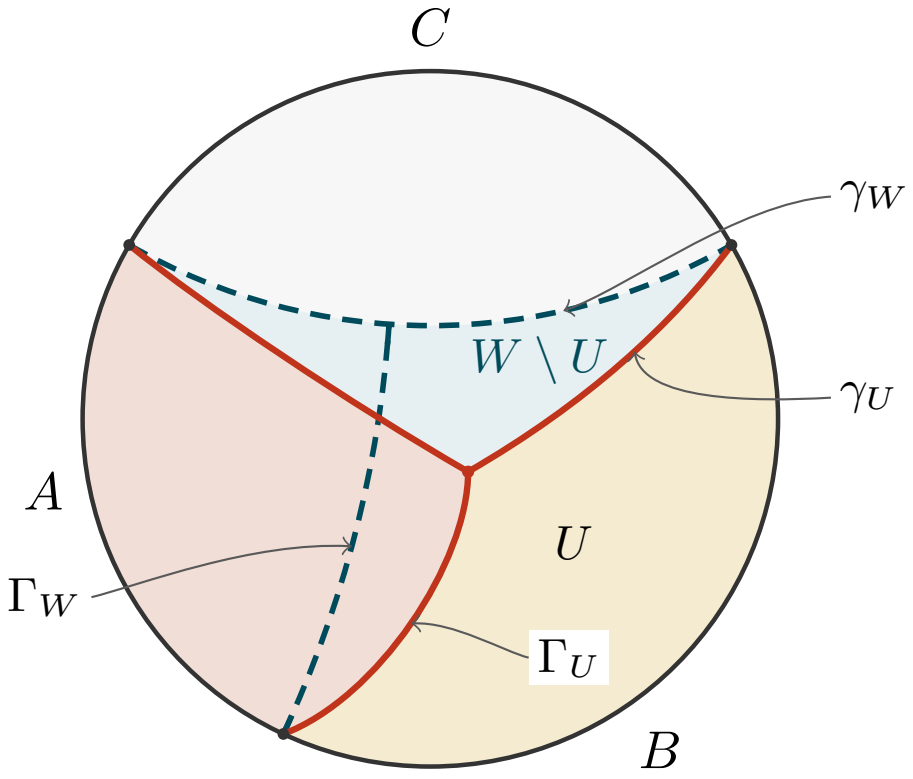
\begin{figure}[t]
\centering
\begin{tikzpicture}[x=1cm,y=1cm,font=\small,
  cutlabel/.style={fill=white,inner sep=1.5pt},
  guide/.style={draw=black!65,line width=.4pt,->},
  truecut/.style={draw=blue!55!green!65!black,line width=1.05pt,dash pattern=on 3.8pt off 2.3pt},
  candidatecut/.style={draw=red!52!brown!85!black,line width=1.2pt}]
\definecolor{wedgeBand}{HTML}{E6F0F2}
\definecolor{partA}{HTML}{F0DED7}
\definecolor{partB}{HTML}{F4EBD0}
\coordinate (L) at (150:2.3);
\coordinate (R) at (30:2.3);
\coordinate (T) at (245:2.3);
\coordinate (J) at (0.2500000000,-0.3500000000);
\coordinate (P) at (-0.2729323342,0.6256437073);
\fill[black!3] (0,0) circle[radius=2.3];
\fill[wedgeBand]
 (L) arc[start angle=-120,end angle=-60,radius=3.983716857408]
     arc[start angle=30,end angle=-210,radius=2.3] -- cycle;
\fill[partA]
 (L) .. controls (-1.5000000000,0.7500000000) and (-0.5294228634,0.1000000000) .. (J)
     .. controls (0.2500000000,-0.9500000000) and (-0.3500000000,-1.8500000000) .. (T)
     arc[start angle=245,end angle=150,radius=2.3] -- cycle;
\fill[partB]
 (J) .. controls (1.0294228634,0.1000000000) and (1.6000000000,0.6200000000) .. (R)
     arc[start angle=30,end angle=-115,radius=2.3]
     .. controls (-0.3500000000,-1.8500000000) and (0.2500000000,-0.9500000000) .. (J) -- cycle;
\draw[truecut]
 (L) arc[start angle=-120,end angle=-60,radius=3.983716857408];
\draw[truecut]
 (T) arc[start angle=-25.000000000000,end angle=-3.928524807446,radius=7.653497737797];
\draw[draw=blue!55!green!65!black,line width=1.05pt]
 (T) arc[start angle=-25,end angle=-24,radius=7.653497737797];
\draw[draw=blue!55!green!65!black,line width=1.05pt]
 (P) arc[start angle=-3.928524807446,end angle=-4.928524807446,radius=7.653497737797];
\draw[candidatecut]
 (L) .. controls (-1.5000000000,0.7500000000) and (-0.5294228634,0.1000000000) .. (J)
     .. controls (1.0294228634,0.1000000000) and (1.6000000000,0.6200000000) .. (R);
\draw[candidatecut]
 (T) .. controls (-0.3500000000,-1.8500000000) and (0.2500000000,-0.9500000000) .. (J);
\draw[black!80,line width=.85pt] (0,0) circle[radius=2.3];
\foreach \p in {L,R,T}{\fill[black!80] (\p) circle[radius=1.1pt];}
\fill[red!52!brown!85!black] (J) circle[radius=1.15pt];
\node[font=\normalsize] at (0,2.59) {$C$};
\node[font=\normalsize] at (-2.56,-.48) {$A$};
\node[font=\normalsize] at (1.52,-2.19) {$B$};
\node[text=blue!55!green!65!black] at (.72,.39) {$W\setminus U$};
\node at (.95,-.82) {$U$};
\node[cutlabel,anchor=west] (pw) at (2.65,1.47) {$\gamma_W$};
\draw[guide] (pw.west) .. controls (2.04,1.43) and (1.28,.85) .. (0.8800000000,0.7146943492);
\node[cutlabel,anchor=west] (pu) at (2.65,.14) {$\gamma_U$};
\draw[guide] (pu.west) .. controls (2.12,.11) and (1.4,.12) .. (1.3515326103,0.4460425000);
\node[cutlabel] (gw) at (-2.55,-1.18) {$\Gamma_W$};
\draw[guide] (gw.east) .. controls (-1.92,-1.1) and (-1.18,-.81) .. (-0.5190789775,-0.8433072427);
\node[cutlabel] (gu) at (.92,-1.58) {$\Gamma_U$};
\draw[guide] (gu.west) .. controls (.49,-1.54) and (.15,-1.34) .. (-0.1277527503,-1.3543134888);
\end{tikzpicture}
\caption{The warm colors mark a candidate-wedge $U\subseteq W$. Dashed curves show the minimal outer cut $\gamma_W$ and the entanglement wedge cross-section $\Gamma_W$ for $A:B$. The solid cuts of $U$ have weights $\gamma_U$ and $\Gamma_U$, giving triway cost $n\gamma_U+2(n-1)\Gamma_U$.}
\label{fig:wedge-triway}
\end{figure}

For $n>1$, we define the R\'enyi reflected entropy by
\begin{equation}\label{eq:renyidefinition}
 \SR^{(n)}(A:B)=\frac{1}{1-n}\log\Tr\sigma^n.
\end{equation}
Let $\mathcal A_n$ be the minimum
triway cut pinned to $A,B,C$, with
tensions $2(n-1)$ on $A:B$ and $n$ on the other two interfaces~\cite{AFLR}. See \figref{fig:wedge-triway}.

\begin{theorem}[R\'enyi reflected entropy]\label{thm:SRn}
Under the same assumptions, for every fixed real $n>1$, we have in probability
\begin{equation}\label{eq:limit}
 \frac{\SR^{(n)}(A:B)}{\log\chi}
 \longrightarrow\frac{\mathcal A_n-n \gamma_W}{n-1}.
\end{equation}
\end{theorem}

Let $R$ be the unnormalized Gaussian reduced matrix on $AB$, scaled so that $\E\Tr R=1$. Then $\rho_{AB}=R/\Tr R$ and
\begin{equation}\label{eq:rawcanonicalpurification}
 |\Psi\rangle=\frac{|\sqrt R\rangle}{\sqrt{\Tr R}}.
\end{equation}

Any matrix $X$ is a vector $|X\rangle$ on
the doubled Hilbert space with inner product defined as $\langle X|Y\rangle=\Tr(X^\dagger Y)$. In computing the reflected entropy, we realign it across $AA^*:BB^*$ as $[\RR(X)]_{aa',bb'}=X_{ab,a'b'}$. Throughout, we use the Schatten norms
\[
 \|X\|_p=\bigl[\Tr\bigl((X^\dagger X)^{p/2}\bigr)\bigr]^{1/p},
 \qquad 1\le p<\infty,
\]
and $\|X\|_\infty=\|X\|_{\op}$ for the operator norm. Throughout, $K$ denotes a positive constant independent of
$\chi$, which may depend on the graph and other fixed
parameters and may change from line to line.

\section{Reflected Entropy}
\label{sec:centering}

We first decompose the doubled state $|R\rangle$ into components associated with different candidate entanglement wedges. We then use this exact decomposition to obtain the effective description of the canonical purification and compute the reflected entropy.

\subsection{Candidate-Wedge Decomposition}

\begin{figure*}[t]
\centering
\begin{minipage}[t]{0.30\textwidth}
\centering
{\small\textbf{(a) Mean plus fluctuation}}\\[7pt]
\begin{tikzpicture}[x=1cm,y=0.8cm]
 \node[draw=black!60,fill=white,rounded corners=1pt,
   minimum width=9mm,minimum height=6mm] (z) at (0,0) {$zz^\dagger$};
 \node at (1.0,0) {$=$};
 \node[tnidentity] (i) at (1.7,0) {$I$};
 \node at (2.4,0) {$+$};
 \node[tncenter] (f) at (3.1,0) {$\Delta$};
 \foreach \v in {z,i,f} {
  \draw[tnedge] (\v.north)--++(0,0.35) node[above,font=\small] {$i$};
  \draw[tnedge] (\v.south)--++(0,-0.35) node[below,font=\small] {$j$};
 }
\end{tikzpicture}\\[4pt]
{\small $\E\Delta=0$,\quad $\E(\Delta^{\otimes2})=\mathrm{Swap}$}
\end{minipage}\hfill
\begin{minipage}[t]{0.33\textwidth}
\centering
{\small\textbf{(b) A disconnected candidate $U$}}\\[2pt]
\TwoTensorCandidateSketch{0}\\[2pt]
{\small $\gamma_U=8,\quad\Gamma_U=0$\\[2pt]
$p_U\sim\chi^{-2}$\\[2pt]
$S_n(\tau_U)=0$}
\end{minipage}\hfill
\begin{minipage}[t]{0.33\textwidth}
\centering
{\small\textbf{(c) The connected wedge $W$}}\\[2pt]
\TwoTensorCandidateSketch{1}\\[2pt]
{\small $\gamma_W=6,\quad\Gamma_W=3$\\[2pt]
$p_W\to1$\\[2pt]
$S_n(\tau_W)/\log\chi\to2\Gamma_W=6$}
\end{minipage}
\caption{Centering on a two-tensor network. In (a), $i,j$ include all tensor legs at that vertex. In (b,c), edge labels are weights and the upper legs belong to $C$. Candidate wedges are labelled by a choice of vertices that are centered ($\Delta$). All three disconnected candidates factorize across $AA^*:BB^*$. Of these, (b) has the largest effective weight [Eq.~\eqref{eq:effectivesectors}]. Centering both tensors gives $W$. Entropy limits hold in probability for fixed $n>0$.}
\label{fig:centering}
\end{figure*}
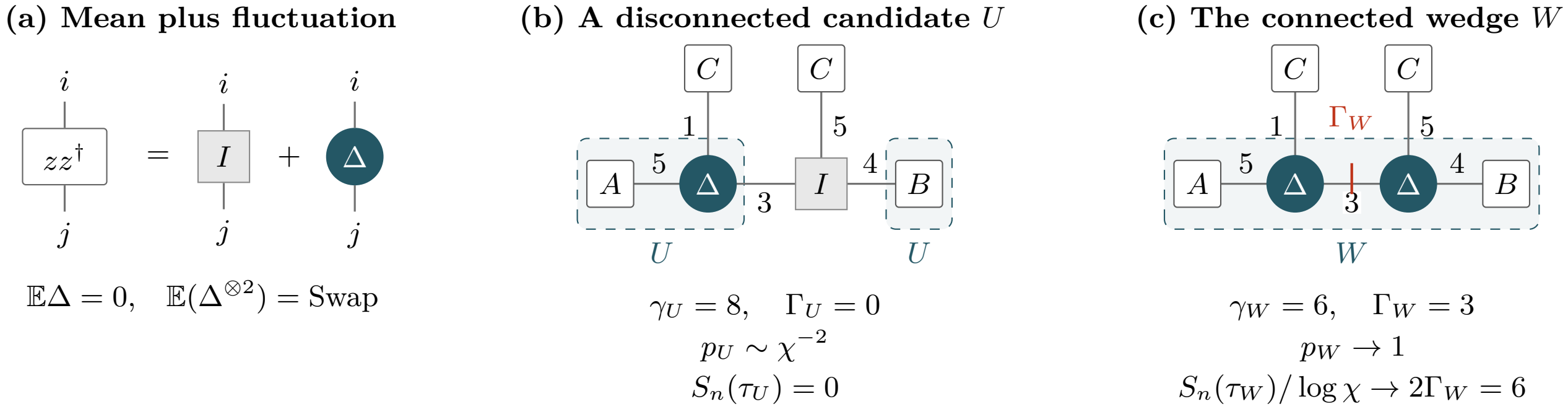

The unnormalized matrix $R$ is geometrically represented by a doubled tensor network. Every bulk vertex $v$ contains one tensor $z_v$ in the ket and its conjugate $z_v^\dagger$ in the bra, forming the local
double $z_vz_v^\dagger$. The first key idea in the proof is then centering, i.e., decomposing every local double into its mean and fluctuation:
\begin{equation}\label{eq:localcentering}
 \begin{aligned}
 z_vz_v^\dagger&=I_v+\Delta_v,\qquad \E\Delta_v=0.
 \end{aligned}
\end{equation}
Expanding the product over bulk vertices gives $R=\sum_U R_U$, where a candidate-wedge $U$ is any region with $A\cup B\subseteq U\subseteq\mathcal V\setminus C$. In $R_U$, every bulk vertex inside $U$ carries $\Delta_v$ and every bulk vertex outside carries $I_v$. All bonds are still contracted. See \figref{fig:centering}.

Equivalently, let $\E_v$ average over the tensor at $v$ and
$\bulk$ denote the set of bulk vertices. Then
\begin{equation}\label{eq:centeringprojection}
 R_U=\prod_{v\in U\cap\bulk}(1-\E_v)
       \prod_{v\in\bulk\setminus U}\E_v R.
\end{equation}
In this decomposition~\cite{EfronStein}, $U$ specifies the region where fluctuations are retained. Each $R_U$ is Hermitian, but need not be positive. 

This allows us to decompose the doubled state as
\begin{equation}\label{eq:eff}
|R\rangle=\sum_U|R_U\rangle,
\end{equation}
where the components are orthogonal after ensemble averaging:
\[
 \E\langle R_U|R_V\rangle=0\qquad(U\ne V).
\]
This is because at a vertex where $U$ and $V$ differ, one factor is centered and the other is constant. Thus
\begin{equation}\label{eq:RUsum}
\E \langle R|R\rangle=\E \Tr(R^2)=\sum_U \E \Tr(R_U^2),
\end{equation}
which is the familiar Ising partition function for the 2nd Renyi entropy \cite{RTN}.

Since $\E(\Delta_v^{\otimes2})=\mathrm{Swap}$, each $R_U$ selects a single Ising configuration in \Eqref{eq:RUsum}, with swap inside $U$ and identity outside. Each edge crossing $\partial U$ contributes $d_e^{-1}$~\cite{RTN}, giving
\begin{equation}\label{eq:componentweight}
 \E\Tr(R_U^2)
 =\chi^{-\gamma_U},
\end{equation}
where $\gamma_U=\sum_{e\in\partial U}w_e$ is the cost of the cut bounding $U$.
Here $\partial U$ is the set of edges with one endpoint in $U$
and the other outside.

The true entanglement wedge $W$ has the largest expected squared
norm, $\chi^{-\gamma_W}$. Set $r_W=\chi^{\gamma_W}$. Summing the other components gives
\begin{align}\label{eq:canonicaltwocopy}
 &r_W\,\E\Tr R^2=1+\delta_\chi,\qquad
   \delta_\chi=\sum_{U\ne W}\chi^{\gamma_W-\gamma_U}.\\[2pt]
 \implies\quad &r_W\,\E\Tr\bigl[(R-R_W)^2\bigr]=\delta_\chi.\label{eq:RRW}
\end{align} 
By uniqueness, there is a gap $g>0$ such that $\gamma_U\ge\gamma_W+g$ for all $U\ne W$. Thus $\delta_\chi=O(\chi^{-g})$. Cutting the original network along $\partial W$ also gives $\rank R\le r_W$.

\subsection{Entanglement within a Candidate-Wedge}
For a candidate-wedge $U$, let $\Gamma_U$ be the minimum $A:B$ cut inside $U$.
The corresponding normalized candidate-wedge state of interest is
\begin{equation}\label{eq:candidatevector}
 \begin{aligned}
 |\phi_U\rangle&=\frac{|R_U\rangle}{\sqrt{\Tr(R_U^2)}}.
 \end{aligned}
\end{equation}
In terms of the realigned matrix $D_U=\sqrt{r_W}\,\RR(R_U)$, the $AA^*$ reduced density matrix is
\begin{equation}\label{eq:componentstate}
 \begin{aligned}
 \tau_U&=\frac{D_UD_U^\dagger}{\Tr(D_UD_U^\dagger)}.
 \end{aligned}
\end{equation}
\begin{lemma}[Candidate-wedge entropies]\label{lem:componententropy}
For each Gaussian candidate component $R_U$ and every fixed finite real $n>0$,
\begin{equation}\label{eq:componententropy}
 \frac{S_n(\tau_U)}{\log\chi}\longrightarrow2\Gamma_U
\end{equation}
in probability.
\end{lemma}
Thus all fixed positive R\'enyi indices give the same leading entropy within a candidate-wedge.

We first prove a lower bound on the entropy using the familiar replica calculation of the $k$th moment, but now for a candidate. For every integer $k\ge2$,
\begin{equation}\label{eq:componentmoments}
 \E\Tr\bigl[(D_UD_U^\dagger)^k\bigr]
 \le K\chi^{-k(\gamma_U-\gamma_W)-2(k-1)\Gamma_U}.
\end{equation}
In the $2k$-copy Wick expansion, centering removes permutations
with fixed points inside $U$, while the exterior carries the
identity. Thus, we have a cost of at least $k\gamma_U$ from $\partial U$.
Along every $A:B$ path inside $U$, the triangle
inequality requires an accumulated Cayley distance of at least
$2(k-1)$, the distance between the two boundary permutations.
Max-flow/min-cut supplies a flow of total weight $\Gamma_U$;
summing the path bounds with these flow weights gives the internal
cost $2(k-1)\Gamma_U$.
The internal edges are disjoint from $\partial U$, so the two
costs add. The finite Wick sum gives the stated moment bound after
the factor $\sqrt{r_W}$ in $D_U$ cancels $k\gamma_W$ from the exponent.
Notably, this is simpler than the full triway optimization of
Refs.~\cite{AFLR,PWW} because $U$ is already fixed: the remaining
$A:B$ problem is an ordinary two-terminal cut, for which
max-flow/min-cut is exact and there is no integrality gap. Applying Markov's inequality to \Eqref{eq:componentmoments} and accounting for the normalization, as detailed in
Appendix~\ref{app:sectors}, we get
\[
 \Tr\tau_U^k\le\chi^{-2(k-1)\Gamma_U+\varepsilon}
\]
with probability tending to one, for every $\varepsilon>0$.
Taking logarithms gives the lower bound on the entropy,
\[
 S_k(\tau_U)\ge
 \left(2\Gamma_U-\frac{\varepsilon}{k-1}\right)\log\chi.
\]

To obtain an upper bound on the entropy, consider the tensor network
representation of $|R_U\rangle$. The identities outside $U$ contract
away, leaving two copies of $U$ glued together along $\partial U$,
with centered doubles $\Delta_v$ at each bulk vertex. Cutting both
copies along an internal minimum cut separates $AA^*$ from $BB^*$,
giving
\begin{equation}\label{eq:componentrank}
 \rank D_U\le\chi^{2\Gamma_U}.
\end{equation}
For real $n>0$, choose an integer $k\ge\max\{2,n\}$ and use
\[
 S_k(\tau_U)\le S_n(\tau_U)\le\log\rank\tau_U
 \le2\Gamma_U\log\chi.
\]
Since $\varepsilon$ is arbitrary, these bounds squeeze
$S_n(\tau_U)/\log\chi$ to $2\Gamma_U$ in probability.

\subsection{The Effective Description}
We can now make precise the effective description proposed
in Refs.~\cite{AFLRI,AFLRII}.
The approximately flat spectrum of $R$ lets us relate the doubled state to the canonical purification.
Applying $(\sqrt x-x)^2\le(x-1)^2$ to the positive eigenvalues of $r_W R$, we obtain
\begin{equation}\label{eq:effectivepurification}
 \Tr\bigl[(\sqrt R-\sqrt{r_W}\,R)^2\bigr]\le r_W\Tr R^2-2\Tr R+\frac{\rank R}{r_W}.
\end{equation}
Using $R=\sum_U R_U$, $\rank R\le r_W$, $\E\Tr R=1$ and \Eqref{eq:canonicaltwocopy}, we obtain the effective description:
\begin{equation}\label{eq:meansquarecomparison}
 \E\Tr\!\left[\left(\sqrt R-\sqrt{r_W}\sum_U R_U\right)^2\right]\le r_W\,\E\Tr R^2-1=\delta_\chi.
\end{equation}

This superposition of candidate wedges motivates a diagonal approximation~\cite{MWW,RP,DKR} for the $AA^*$ reduced density matrix on an auxiliary direct-sum space,
\begin{equation}\label{eq:effectivesectors}
 \begin{aligned}
 \sigma_{\rm eff}&=\bigoplus_U p_U\frac{I_{d_U}}{d_U},\\
 p_U&=\frac{\chi^{\gamma_W-\gamma_U}}{1+\delta_\chi},\qquad
 d_U=\chi^{2\Gamma_U},
 \end{aligned}
\end{equation}
where the probability of each component is fixed by the expected squared norm \Eqref{eq:componentweight}.
For every fixed real $n>0$, its moments are
\begin{equation}\label{eq:effectivemomentleading}
 \Tr\sigma_{\rm eff}^n=
 \frac{\sum_U\chi^{-n(\gamma_U-\gamma_W)-2(n-1)\Gamma_U}}
 {(1+\delta_\chi)^n}.
\end{equation}
Since $\delta_\chi\to0$, $p_W\to1$ selects $W$ for the von Neumann entropy.
For $n>1$, a smaller internal cut can offset a suppressed weight, yielding the triway cut formula.
This model provides intuition for both results, which we now prove without assuming that the physical reduced density matrix has a direct-sum decomposition over candidate wedges.

\subsection{Reflected Entropy}\label{sec:SR}
Combining Eqs.~\eqref{eq:RRW} and~\eqref{eq:meansquarecomparison} with the squared triangle inequality gives
\begin{equation}\label{eq:canonicalsqrt}
 \E\Tr\bigl[(\sqrt R-\sqrt{r_W}\,R_W)^2\bigr]\le4\delta_\chi.
\end{equation}
Since $\Tr R\to1$ in probability, normalization and partial trace
then give $\|\sigma-\tau_W\|_1\to0$ in probability; the normalization
details are in Appendix~\ref{app:endpoint}.
Continuity of the von Neumann entropy~\cite{Audenaert} then implies
$[S(\sigma)-S(\tau_W)]/\log\chi\to0$ in probability.
Applying Lemma~\ref{lem:componententropy} at $U=W$ and $n=1$, we obtain
\[
 \frac{S_R(A:B)}{\log\chi}\longrightarrow2\Gamma_W
 \qquad\text{in probability}.
\]
This proves Theorem~\ref{thm:SR}.

\section{R\'enyi Reflected Entropy}
\label{sec:SRn}
We now prove Theorem~\ref{thm:SRn}. The diagonal approximation \Eqref{eq:effectivemomentleading} predicts
\begin{gather}\label{eq:outerpenalty}
F_U(n)=n(\gamma_U-\gamma_W)+2(n-1)\Gamma_U,\\
\frac{S_R^{(n)}}{\log \chi}\longrightarrow\frac{F(n)}{n-1}=\frac{\min_U F_U(n)}{n-1}=\frac{\mathcal A_n-n\gamma_W}{n-1}.
\end{gather}
We prove this prediction in three steps.

\emph{1. Approximate the square root by a polynomial on its actual support.---}
The root-mean-square error allowed by \Eqref{eq:meansquarecomparison} can exceed the norm scale $\chi^{-F(n)/(2n)}$ probed by the R\'enyi moment. We therefore use higher powers of $R$ to obtain a better approximation. Fix $0<\alpha<g/2$. The nonzero eigenvalues
of $r_W R$ are $1+O(\chi^{-\alpha})$ with probability tending to one
(Appendix~\ref{app:flatness}). We approximate the square root
by $x$ times the degree-$J$ Taylor polynomial of $x^{-1/2}$ about $x=1$:
\begin{equation}\label{eq:mainpolynomial}
 \begin{aligned}
 p_J(x)&=x\sum_{j=0}^J\frac{(-1)^j(2j)!}{4^j(j!)^2}(x-1)^j,\\
 P_J&=r_W^{-1/2}p_J(r_W R),
 \end{aligned}
\end{equation}
where $p_J(1)=1$ and $p_J(0)=0$. The approximation is exact on the kernel. Taylor's theorem then gives, with probability tending to one,
\begin{equation}\label{eq:taylorerror}
 \|\sqrt R-P_J\|_2\le K\chi^{-(J+1)\alpha}.
\end{equation}
Choose $J=\lfloor F(n)/(2n\alpha)\rfloor$, so $(J+1)\alpha>F(n)/(2n)$.

\begin{figure}[tb]
\centering
\begin{tikzpicture}[x=1.47cm,y=.455cm,font=\small]
 \draw[->] (-.07,0)--(3.8,0) node[right] {$n$};
 \draw[->] (0,-.08)--(0,6.65) node[above] {exponent};
 \foreach \x/\s in {0/1,1.5/{3/2},3/2}{
   \draw (\x,0)--++(0,-.12) node[below] {$\s$};}
 \foreach \y in {2,3,4,6}{
   \draw (0,\y)--++(-.04,0) node[left] {$\y$};}
 \draw[black!35,dotted] (0,3)--(1.5,3)--(1.5,0);
 \draw[black!55] (0,0)--(3,6) node[right,black] {$F_W$};
 \draw[black!55] (0,2)--(3,4) node[right,black] {$F_U$};
 \draw[black!75,dashed] (0,0)--(3,4);
 \draw[ink,line width=1.3pt] (0,0)--(1.5,3)--(3,4);
 \fill[ink] (1.5,3) circle (1.5pt);
 \node[ink] at (.93,5.35) {$F(n)$};
 \draw[ink,thin] (1.05,4.97)--(1.5,3.22);
\end{tikzpicture}
\caption{For the network in Fig.~\ref{fig:centering}, $F_W=6(n-1)$ and $F_U=2n$. Interpolating before minimizing gives the blue curve, with a transition at $n=3/2$. Interpolating the integer minima gives the dashed chord.}
\label{fig:interpolation}
\end{figure}
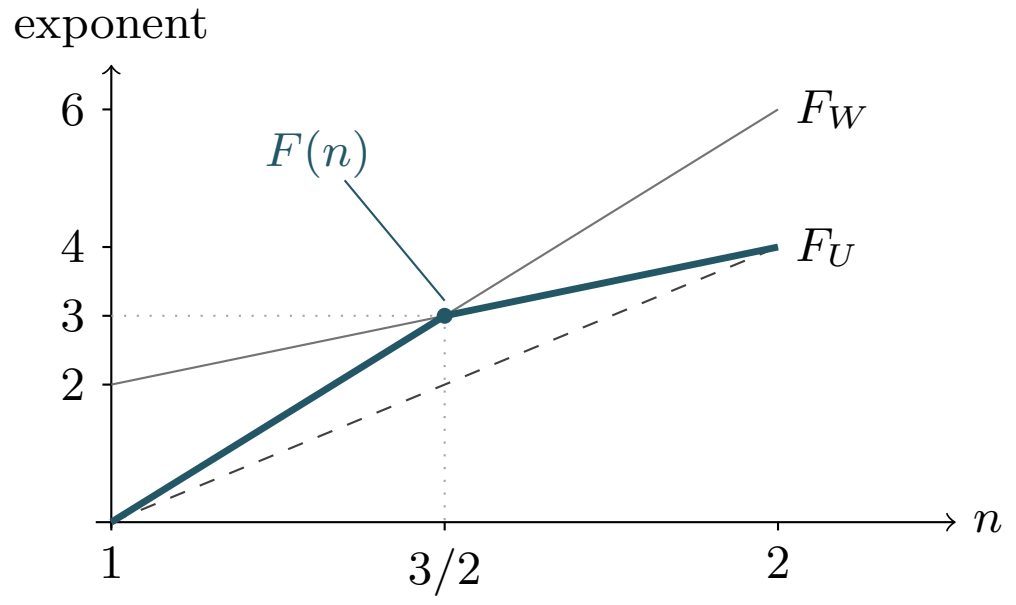

\emph{2. Lower bound on entropy.---}
The minimizing triway cut can be chosen inside $W$~\cite[Lemma~3]{AFLR}. We therefore expand only over vertices of $W$, centering in $U$, averaging in $W\setminus U$ and leaving the exterior of $W$ unaveraged,
\begin{equation}\label{eq:components}
 P_J=\sum_{A\cup B\subseteq U\subseteq W}P_{J,U}.
\end{equation}
Write $X_U=\RR(P_{J,U})$ and $X=\RR(P_J)=\sum_U X_U$.
For every integer $\ell\ge1$, we have
\begin{equation}\label{eq:mainupper}
 \E\Tr\bigl[(X_UX_U^\dagger)^\ell\bigr]
 \le K\chi^{-F_U(\ell)}.
\end{equation}
For each term in the polynomial approximation $r_W^{k-1/2}R^k$, Lemma~11 of Ref.~\cite{AFLR} supplies the outer cut cost. Centering forbids isolated replica blocks in $U$. The perimeter and internal flow argument of Sec.~\ref{sec:centering} then gives the same exponent for every $k$ after rescaling. The Schatten triangle inequality combines the powers (Appendix~\ref{app:upper}).

For real-valued $n\in[\ell,\ell+1]$, set $\theta=n-\ell$. Then we can use H\"older's inequality:
\begin{equation}\label{eq:interpolation}
 \begin{aligned}
 &\E\Tr[(X_UX_U^\dagger)^n]\\
 &\le\bigl(\E\Tr[(X_UX_U^\dagger)^\ell]\bigr)^{1-\theta}
       \bigl(\E\Tr[(X_UX_U^\dagger)^{\ell+1}]\bigr)^\theta\\
 &\le K\chi^{-F_U(n)}.
 \end{aligned}
\end{equation}
The exponent is preserved because $F_U(t)$ is linear. The
triangle inequality and the finite sum over candidates then give
\begin{equation}\label{eq:polynomialupper}
 \E\Tr\bigl[(XX^\dagger)^n\bigr]\le K\chi^{-F(n)}.
\end{equation}
This is the key to the continuation in $n$. Interpolating the integer minima would miss a change of minimizer between integers [Fig.~\ref{fig:interpolation}].

By Markov's inequality, $\|X\|_{2n}=O_{\Prob}(\chi^{-F(n)/(2n)})$.\footnote{$O_{\Prob}(1)$ denotes a quantity bounded in probability. $o_{\Prob}(1)$
denotes convergence to zero in probability.\label{f1}} Realignment preserves the $2$-norm, which bounds the $2n$-norm. Thus \Eqref{eq:taylorerror} and $\Tr R\to1$ give
\begin{equation}\label{eq:momenttight}
 \Tr\sigma^n=O_{\Prob}(\chi^{-F(n)}).
\end{equation}

\emph{3. Upper bound on entropy.---}
To achieve this, we need a lower
bound on $\Tr\sigma^n$ matching \Eqref{eq:momenttight}.
Consider an orthogonal projector $\Pi_U$ of rank at most $d_U$ on $AA^*$. If its
range carries
weight $q_U=\Tr(\Pi_U\sigma)$, then H\"older's inequality gives
\[
 \Tr\sigma^n\ge\frac{q_U^n}{d_U^{n-1}}.
\]
For a minimizing $U$, \Eqref{eq:effectivesectors} gives
$p_U^n/d_U^{n-1}\sim\chi^{-F(n)}$. Thus it suffices to find
\emph{one} such subspace with $q_U\ge(1-o_{\Prob}(1))p_U$,
regardless of how the remaining weight is distributed.

We allow for possible degeneracy in the triway cut, unlike Theorem~1 of Ref.~\cite{AFLR}. Among the minimizers of $F_U(n)$ inside $W$, choose a region $U$ with the fewest vertices. For any candidate $V\subsetneq U$, restricting an internal cut gives $\Gamma_V\le\Gamma_U$. We must then have $\gamma_V>\gamma_U$, since otherwise $F_V(n)\le F_U(n)$, contradicting our choice of $U$. Thus, in the network restricted to $U$, $\partial U$ is the unique minimum cut separating $AB$ from the open legs along $\partial U$.

Cut the network along $\partial U$ and let $M_U$ be the map from
the cut space of dimension $r_U=\chi^{\gamma_U}$ to $AB$, normalized so that $\E(M_U^\dagger M_U)=I_{r_U}$. Here we use the original tensors
inside $U$, without centering. Since cutting the original network along
$\partial U$ expresses $|\psi\rangle_{ABC}$ as a sum of product states
whose $AB$ factors lie in the image of $M_U$, this image contains
the support of $\rho_{AB}$. The minimality of $\gamma_U$ ensures $\|M_U^\dagger M_U-I_{r_U}\|_{\op}
=o_{\Prob}(1)$ (Appendix~\ref{app:flatness}).\textsuperscript{\ref{f1}} Thus
$H_U=M_UM_U^\dagger$ acts as the identity up to $o_{\Prob}(1)$
on this range. In particular,
\begin{equation}\label{eq:cutoverlap}
 \frac{|\Tr(\sqrt{\rho_{AB}}\,H_U)|^2}{\Tr H_U^2}
 =(1+o_{\Prob}(1))\frac{r_W}{r_U},
\end{equation}
since $\Tr H_U^2\sim r_U$ and flatness at $W$ gives
$\Tr\sqrt{\rho_{AB}}\sim\sqrt{r_W}$ in probability.
Roughly speaking, restricting to the entanglement wedge $W$ compresses
the $r_U$-dimensional cut space to one of dimension $r_W$. The squared
overlap in \Eqref{eq:cutoverlap} is precisely this compression ratio
at leading order.

Geometrically, up to an overall normalization, $H_U$ is precisely
the doubled network described before \Eqref{eq:componentrank}, with
the centered doubles $\Delta_v$ replaced by the original doubles
$z_vz_v^\dagger$. Thus the same rank bound applies,
$\rank\RR(H_U)\le d_U$. Take $\Pi_U$ to project onto the
column space of $\RR(H_U)$. Since $\sigma$ is the $AA^*$ reduced
density matrix of $|\Psi\rangle$, we have
\[
 q_U=\langle\Psi|\Pi_U\otimes I|\Psi\rangle
 =\|(\Pi_U\otimes I)|\Psi\rangle\|^2.
\]
Since $(\Pi_U\otimes I)|H_U\rangle=|H_U\rangle$,
Cauchy--Schwarz gives
\begin{equation}\label{eq:cutweight}
 q_U\ge\frac{|\Tr(\sqrt{\rho_{AB}}\,H_U)|^2}{\Tr H_U^2}
 =(1+o_{\Prob}(1))p_U,
\end{equation}
where we used $r_W/r_U=(1+\delta_\chi)p_U$. No orthogonality
between subspaces for different $U$ is required. We conclude that
\begin{equation}\label{eq:momentlower}
 \Tr\sigma^n\ge (1-o_{\Prob}(1))\chi^{-F(n)}.
\end{equation}
Combining this with \Eqref{eq:momenttight}, we obtain
\begin{equation}\label{eq:tightentropy}
 S_R^{(n)}=\frac{F(n)}{n-1}\log\chi+O_{\Prob}(1)
\end{equation}
for fixed $n>1$, proving Theorem~\ref{thm:SRn}.

\section{Discussion}
\label{sec:disc}
We can also prove $S_R=2\Gamma_W\log\chi+O_{\Prob}(1)$ (Appendix~\ref{app:endpoint}). Moreover, by uniqueness of the entanglement wedge and finiteness of the graph, $W$ minimizes $F_U(n)$ throughout some interval $1<n\le n_0$. For any $n_\chi\to1^+$, we eventually have
$S_R^{(n_0)}\le S_R^{(n_\chi)}\le S_R$.
Thus $S_R^{(n_\chi)}=2\Gamma_W\log\chi+O_{\Prob}(1)$ even in this joint limit.
The limits $n\to1^+$ and $\chi\to\infty$ therefore commute at leading order.
For holographic examples where the limits $n\to1^+$ and $G_N\to0$ fail
to commute, see Refs.~\cite{AkersPenington,DMRConstrained}.
Appendix~\ref{app:generalpower} extends both results to purifications built from $\rho_{AB}^{m/2}$ for every fixed real $m>0$.

For $R^k$, averaging a vertex permits several Wick pairings, so the centered components differ from $R_U^k$. These pairings suggest a connection to the Temperley--Lieb sectors of Ref.~\cite{AFLRII}, which encode repeated wedge cross sections. Their relation to finer spectral structure near transitions remains open.

\emph{Formal verification.---}
We provide Lean~\cite{Lean} proofs of Theorems~\ref{thm:SR} and~\ref{thm:SRn} and Lemma~\ref{lem:componententropy} in Ref.~\cite{RTNIVLean}.

\section*{Acknowledgments}
P.R. thanks Ven Chandrasekaran for providing a ChatGPT Pro account. He is grateful to the people of India for their support of basic science. P.R.'s work is supported by the Department of Atomic Energy, Government of India, under Project Identification Number RTI-4012. 
CA is supported by the Heising-Simons Foundation under Grant 2024-4848.
TF is supported by the DOE award number DE-SC0015655.
SL is supported by DOE grant DE-SC001010.

\section*{AI Use Disclosure}
We used ChatGPT~6.1 Sol to obtain the original proof, which we simplified, restructured and wrote up. ChatGPT~6.3 Astra helped us simplify the proof further.
ChatGPT also identified an error in the proof of Lemma~32 in
Appendix~B.3 of Ref.~\cite{AFLR}. We used Codex to revise the text and figures, prepare the
\LaTeX{} manuscript, and formalize the proofs in Lean.

\section*{Data Availability}
The Lean source files, verification records and instructions for reproducing the checks are available on \href{https://doi.org/10.5281/zenodo.25301377}{Zenodo}~\cite{RTNIVLean}.

\clearpage
\onecolumngrid
\begin{center}
 {\large\bfseries End Matter}\\[4pt]
 {\normalsize Proofs}
\end{center}
\appendix
\setcounter{secnumdepth}{2}
\renewcommand{\theHsection}{appendix.\Alph{section}}
\renewcommand{\theHsubsection}{\theHsection.\arabic{subsection}}
\makeatletter
\@addtoreset{equation}{section}
\makeatother
\setcounter{equation}{0}
\renewcommand{\theequation}{\Alph{section}\arabic{equation}}
\renewcommand{\theHequation}{appendix.\Alph{section}.\arabic{equation}}

\twocolumngrid
\section{Normalization and Spectral Estimates}\label{app:estimates}

\subsection{Normalizing a Candidate-Wedge}\label{app:sectors}
For Lemma~\ref{lem:componententropy}, we need a lower bound on the
denominator in \Eqref{eq:componentstate}. Set
\begin{equation}\label{eq:componentnormalization}
 Q_U=\chi^{\gamma_U-\gamma_W}\Tr(D_UD_U^\dagger)
     =\chi^{\gamma_U}\Tr(R_U^2).
\end{equation}
By \Eqref{eq:componentweight}, $\E Q_U=1$. Since $Q_U$ is a
polynomial of degree at most $4|\bulk|$ in real Gaussian variables,
Gaussian anti-concentration~\cite{CW,Lovett} gives
$\Prob(Q_U<t)\le\omega(t)$, where $\omega(t)\to0$ as $t\to0^+$
uniformly in $\chi$.

For fixed integer $k\ge2$, \Eqref{eq:componentstate} gives
\[
 \Tr\tau_U^k=\frac{\Tr[(D_UD_U^\dagger)^k]}
 {\chi^{k(\gamma_W-\gamma_U)}Q_U^k}.
\]
On $Q_U\ge\chi^{-\varepsilon/(2k)}$, the factor $Q_U^{-k}$
costs at most $\chi^{\varepsilon/2}$. Applying Markov's inequality
to the numerator using \Eqref{eq:componentmoments}, we obtain
\begin{equation}\label{eq:componenttail}
 \begin{aligned}
 &\Prob\bigl(\Tr\tau_U^k>\chi^{-2(k-1)\Gamma_U+\varepsilon}\bigr)\\
 &\quad\le\omega(\chi^{-\varepsilon/(2k)})
       +K\chi^{-\varepsilon/2}\longrightarrow0
 \end{aligned}
\end{equation}
for every $\varepsilon>0$. On the null event $Q_U=0$ we use a
fixed product state.

\subsection{The Dominant Wedge}\label{app:endpoint}
Since $\rank R\le r_W$ and $\E\Tr R=1$,
\Eqref{eq:canonicaltwocopy} gives
\begin{equation}\label{eq:endpointnormalization}
 \E(\Tr R-1)^2\le r_W\,\E\Tr R^2-1=\delta_\chi.
\end{equation}
Thus $\Tr R\to1$ in probability (Secs.~\ref{sec:SR} and~\ref{sec:SRn}).
Let $u=|\sqrt R\rangle$ and $v=\sqrt{r_W}\,|R_W\rangle$.
Equation~\eqref{eq:canonicalsqrt} gives
$\|u-v\|=O_{\Prob}(\chi^{-g/2})$. Since $\|u\|^2=\Tr R\to1$,
we also have $\|v\|^2=\Tr(D_WD_W^\dagger)\to1$.
The trace distance can only decrease under partial trace, so
\begin{equation}\label{eq:tracedistance}
 \tfrac12\|\sigma-\tau_W\|_1
 \le\left\|\frac u{\|u\|}-\frac v{\|v\|}\right\|
 \le\frac{2\|u-v\|}{\|u\|}.
\end{equation}
Since the right side is $O_{\Prob}(\chi^{-g/2})$ and
$\log\dim\mathcal H_{AA^*}=O(\log\chi)$, entropy continuity~\cite{Audenaert}
gives $S(\sigma)-S(\tau_W)=o_{\Prob}(1)$.

To obtain the bounded error in Sec.~\ref{sec:disc}, use
\Eqref{eq:componentmoments} at $k=2$. Markov's inequality and
$\Tr(D_WD_W^\dagger)\to1$ give $d_W\Tr\tau_W^2=O_{\Prob}(1)$.
By the rank bound \Eqref{eq:componentrank},
\[
 0\le\log d_W-S(\tau_W)
 \le\log\!\bigl(d_W\Tr\tau_W^2\bigr).
\]
Thus $S_R=2\Gamma_W\log\chi+O_{\Prob}(1)$.

\subsection{Flatness of the Cut Maps}\label{app:flatness}
For Steps 1 and 3 of Sec.~\ref{sec:SRn}, we adapt
Ref.~\cite[Proposition~3.3]{CPWW} to control every nonzero
eigenvalue, strengthening Ref.~\cite[Theorem~3.4]{CPWW} for flat bonds.

On each side $s=W,W^c$ of $\partial W$, let $M_s$ map the cut
indices to the boundary, with $\E G_s=I_{r_W}$ for
$G_s=M_s^\dagger M_s$. By \Eqref{eq:localcentering},
$G_s-I_{r_W}=\sum_{T\ne\varnothing}K_T$, where $K_T$ has centered
doubles precisely at the bulk vertices in $T\subseteq s$.
For fixed integer $\ell\ge1$, we claim
\begin{equation}\label{eq:gram}
 \E\Tr K_T^{2\ell}\le K\,r_W\chi^{-\ell g}.
\end{equation}

In the Wick expansion, assign each permutation $\pi$ height
$h=d(\pi,\id)$ in Cayley distance. The cut inputs carry a full
cycle of height $2\ell-1$ and the boundary outputs have height
zero. As in Sec.~\ref{sec:centering}, centering forces
$h\ge\ell$ on $T$.

For $j=1,\ldots,2\ell-1$, cut the graph between vertices of
height at least $j$ and the rest. An edge with endpoint heights
$h,h'$ crosses $|h-h'|$ such cuts. Since
$d(\pi,\pi')\ge|h-h'|$, the energy is at least the sum of
their costs. Gluing back the other side gives an $AB:C$ cut
at each level. The first $\ell$ move all of $T$ across the
original cut and hence cost at least $\gamma_W+g$ each.
The total cost is at least $(2\ell-1)\gamma_W+\ell g$.
The open indices contribute $r_W^{2\ell}$, giving \Eqref{eq:gram}.

For $0<\alpha<g/2$, choose $\ell(g-2\alpha)>\gamma_W$.
For any fixed $c>0$, Markov's inequality and
$\|K_T\|_{\op}^{2\ell}\le\Tr K_T^{2\ell}$ give
\[
 \Prob(\|K_T\|_{\op}>c\chi^{-\alpha})
 \le Kc^{-2\ell}\chi^{\gamma_W-\ell(g-2\alpha)}.
\]
Taking $c=2^{-|\bulk|}$ and summing over $T$ gives
$\|G_s-I_{r_W}\|_{\op}\le\chi^{-\alpha}$ on both sides
with probability tending to one.

\emph{Step 1.---}Since $r_W R=M_W G_{W^c}^{\mathsf T}M_W^\dagger$,
where the transpose is in the cut basis, its nonzero spectrum
is that of
$G_W^{1/2}G_{W^c}^{\mathsf T}G_W^{1/2}$. Thus all $r_W$ nonzero
eigenvalues are $1+O(\chi^{-\alpha})$. Taylor's theorem gives
an error $O(\chi^{-(J+1)\alpha})$ per eigenvalue of $r_W R$.
The factor $r_W^{-1/2}$ in \Eqref{eq:mainpolynomial} cancels
$\sqrt{r_W}$ in the $2$-norm, giving \Eqref{eq:taylorerror}.

\emph{Step 3.---}On the inside of the chosen $U$, each of
the first $\ell$ cuts bounds a proper candidate $V\subsetneq U$.
Use $r_U$ in place of $r_W$ and the positive gap
$\min_{V\subsetneq U}(\gamma_V-\gamma_U)$ in place of $g$.
This proves $\|M_U^\dagger M_U-I_{r_U}\|_{\op}=o_{\Prob}(1)$
as needed for \Eqref{eq:cutoverlap}. If no such $V$ exists,
the Gram matrix is exactly the identity.

\clearpage
\section{Integer Component Moments}\label{app:upper}
To prove \Eqref{eq:mainupper}, we first spell out the decomposition
in \Eqref{eq:components}. As in \Eqref{eq:centeringprojection},
\begin{equation}\label{eq:componentprojection}
 P_{J,U}=\prod_{v\in U\cap\bulk}(1-\E_v)
       \prod_{v\in(W\setminus U)\cap\bulk}\E_v P_J.
\end{equation}
The vertices outside $W$ remain unaveraged so that summing over $U$
recovers $P_J$ exactly.

\paragraph{Centering a power.}
Apply \Eqref{eq:componentprojection} to one monomial
$r_W^{k-1/2}R^k$. At a vertex in $U$ we center
$(z_vz_v^\dagger)^{\otimes k}$ as a whole. In the $\ell$th
moment the $2\ell$ factors therefore give $2\ell$ blocks of $k$
Wick labels each. Let $q_v$ partition these blocks according to
which are connected by Wick contractions~\cite[Sec.~3.2]{AFLR}.

At an averaged vertex, each factor is averaged separately, so
every block is isolated and $q_v=\id$, the discrete partition.
At a centered vertex, a block contracted entirely within itself
cancels against its mean. More generally, an assignment with
$s>0$ isolated blocks has coefficient $(1-1)^s=0$. Hence on $U$
there are no singletons. For $k=1$ this is exactly the absence
of fixed points used in \Eqref{eq:componentmoments}.

\paragraph{Counting the cost.}
A Wick configuration contributes $\chi^{-E_{\rm Wick}}$, with
$E_{\rm Wick}$ the sum of edge weights times Cayley distances.
The flow bound in Ref.~\cite[Lemma~11, Eqs.~(4.2) and (4.3)]{AFLR},
with $m=2k$ and $n=\ell$, gives
\begin{equation}\label{eq:partitionbound}
 E_{\rm Wick}\ge 2\ell(k-1)\gamma_W
  +\sum_{e=\{x,y\}\in E'}w_e\,d(q_x,q_y).
\end{equation}
Here $E'$ consists of the edges inside $W$ and those in
$\partial W$. The lemma assigns the discrete partition to
the exposed ends of $\partial W$ in this sum, even though the
original exterior permutations were unrestricted.
The first term is the outer flow $\gamma_W$ times the Cayley
length of $2\ell$ disjoint $k$-cycles.

For $k=1$ this length vanishes. To see directly why
\Eqref{eq:partitionbound} still holds, an outer maximum flow
saturates every edge of $\partial W$. From the inner endpoint of
each such edge to $C$, the triangle inequality gives at least
the distance to the identity. Summing with the flow weights pays
for $\partial W$. Inside $W$, passing from permutations to their
cycle partitions only decreases distances~\cite[Lemma~6]{AFLR}.
For $\ell=1$ the same flow bound applies since its derivation
uses the boundary pairing along each path separately.

The distance is $d(q,q')=\#q+\#q'-2\#(q\vee q')$, where
$\#$ counts parts and the join imposes both sets of identifications.
On $U$, the $2\ell$ blocks form at most $\ell$ parts, so
$d(q,\id)=2\ell-\#q\ge\ell$. Each edge of $\partial U$ thus
costs at least $\ell$ times its weight. Inside $U$, the boundary
partitions each have $\ell$ pairs and their join has one part,
so their distance is $2(\ell-1)$. The $A:B$ flow of
Sec.~\ref{sec:centering} has value $\Gamma_U$ and uses only
edges inside $U$, disjoint from $\partial U$. Thus
\Eqref{eq:partitionbound} gives
\begin{equation}\label{eq:wickenergy}
 \begin{aligned}
 E_{\rm Wick}\ge{}&2\ell(k-1)\gamma_W+\ell\gamma_U\\
                 &+2(\ell-1)\Gamma_U.
 \end{aligned}
\end{equation}
The $2\ell$ factors of $r_W^{k-1/2}$ subtract
$(2\ell k-\ell)\gamma_W$ from the exponent in \Eqref{eq:wickenergy}.
This leaves $F_U(\ell)$ for every $k$, with zero internal cost
when $\ell=1$.

\paragraph{Summing the terms.}
For $N$ matrices and $p\ge1$, the triangle inequality and
convexity give
\begin{equation}\label{eq:finitesum}
 \Big\|\sum_{i=1}^N Y_i\Big\|_p^p
 \le\Big(\sum_i\|Y_i\|_p\Big)^p
 \le N^{p-1}\sum_i\|Y_i\|_p^p.
\end{equation}
The Wick sum is finite. Applying \Eqref{eq:finitesum} to the
realigned monomials with their coefficients at $p=2\ell$
proves \Eqref{eq:mainupper}. Applying it to the $X_U$ at
$p=2n$ and then averaging gives \Eqref{eq:polynomialupper}
from \Eqref{eq:interpolation}. Neither step assumes orthogonality.

\section{Positive Powers}\label{app:generalpower}
For fixed $m>0$, let
\begin{equation}\label{eq:positivepower}
 |\Psi_m\rangle=\frac{|\rho_{AB}^{m/2}\rangle}{\sqrt{\Tr\rho_{AB}^m}},
 \qquad \sigma_m=\Tr_{BB^*}|\Psi_m\rangle\langle\Psi_m|.
\end{equation}
Theorems~\ref{thm:SR} and~\ref{thm:SRn} hold with $\sigma_m$
in place of $\sigma$, including the bounded errors of
Sec.~\ref{sec:disc}.

For the upper moment bound, set $V_m=r_W^{-1/2}\allowbreak(r_W R)^{m/2}$.
The vector in \Eqref{eq:positivepower} is $|V_m\rangle/\|V_m\|_2$.
By Appendix~\ref{app:flatness}, $\Tr V_m^2\to1$ in probability.
Replace $p_J$ in \Eqref{eq:mainpolynomial} by $x$ times the
degree-$J$ Taylor polynomial of $x^{m/2-1}$ about one. It still
vanishes at zero and gives the same error \eqref{eq:taylorerror}
for $V_m$. The argument of Appendix~\ref{app:upper} is independent
of the coefficients, so \Eqref{eq:momenttight} follows for $\sigma_m$.

For the lower bound, $\rho_{AB}^{m/2}$ has the same support as
$\rho_{AB}$ and flatness at $W$ gives
$\Tr(\rho_{AB}^{m/2})/\sqrt{\Tr\rho_{AB}^m}\sim\sqrt{r_W}$.
Thus Eqs.~\eqref{eq:cutoverlap}--\eqref{eq:momentlower} apply
to $|\Psi_m\rangle$ as well.

Finally, flatness gives $\|V_m-\sqrt{r_W}\,R\|_2=O_{\Prob}(\chi^{-\alpha})$.
Together with \Eqref{eq:RRW}, this lets us apply the comparison
in \Eqref{eq:tracedistance} and transfer the bounded error for
$S(\tau_W)$ to $S(\sigma_m)$. The same monotonicity argument as
in Sec.~\ref{sec:disc} covers $n_\chi\to1^+$.

\end{document}